\documentclass[aps,pra,reprint,amsmath,amssymb,nofootinbib,notitlepage]{revtex4-2}
\usepackage{graphicx}
\usepackage{tikz}
\usepackage{microtype}
\usepackage[hidelinks]{hyperref}
\hypersetup{pdfauthor={Gurvir Singh},pdftitle={Schmidt number of two-ququart PPT states and indecomposable 2-positive maps}}
\newcommand{\C}{\mathbb C}

\newcommand{\ket}[1]{\lvert #1\rangle}
\newcommand{\bra}[1]{\langle #1\rvert}
\newcommand{\pr}[1]{\ket{#1}\!\bra{#1}}
\newcommand{\tr}{\operatorname{Tr}}
\newcommand{\rank}{\operatorname{rank}}

\newcommand{\SN}{\operatorname{SN}}
\newcommand{\SR}{\operatorname{SR}}
\newcommand{\op}{\mathrm{op}}
\newcommand{\hs}{\mathrm{HS}}
\newcommand{\id}{\mathrm{id}}
\newcommand{\T}{\mathsf T}
\newcommand{\cS}{\mathcal S}
\newcommand{\cA}{\mathcal A}
\newcommand{\mppt}{M_{\mathrm{PPT}}}
\newcommand{\egap}{\hfill$\square$\par}
\newtheorem{theorem}{Theorem}
\newtheorem{lemma}{Lemma}
\newtheorem{corollary}{Corollary}
\newenvironment{dem}{\par\noindent\textit{Proof.}\ }{\egap}
\begin{document}
\title{Schmidt number of two-ququart PPT states and indecomposable 2-positive maps}
\author{Gurvir Singh}
\email{gurvirsingh@hri.res.in}
\affiliation{Harish-Chandra Research Institute, Chhatnag Road, Jhunsi, Allahabad 211019, India}

\begin{abstract}
The Schmidt number of entangled states with a positive partial transpose (PPT) can be arbitrarily large. An important problem is to determine the minimum local dimension required to realize such states of a given Schmidt number. We show that $d=4$ is the smallest $d$ for which a PPT state in $\C^d\otimes\C^d$ can have Schmidt number three. We obtain such a state of rank eight by a local extension of a PPT entangled state in $\C^2\otimes\C^4$. The same quadratic form that detects entanglement in the $2\otimes4$ state certifies the Schmidt number of its extension. Correspondingly, we also obtain an indecomposable $2$-positive map from $M_4(\C)$ to $M_4(\C)$. The associated Schmidt number witness has a single negative eigenvalue. We also show that the positive map obtained after a Choi decomposition is indecomposable for every choice of the local direction on either subsystem.
\end{abstract}
\maketitle

\section{Introduction}

The Schmidt rank of a bipartite pure state characterizes the dimensionality of its entanglement. The notion of Schmidt number was introduced by Terhal and Horodecki~\cite{TH} to generalize the Schmidt rank to bipartite mixed states. The Schmidt number of a mixed state is the smallest integer $k$ for which it can be expressed as a convex combination of pure states of Schmidt rank at most $k$. In particular, states having Schmidt number one are precisely the separable states. An important result of Ref.~\cite{TH} is that $k$-positive maps play the same role in the detection of states of Schmidt number greater than $k$ as positive maps do in the detection of entanglement~\cite{HHH}.

Subsequently, Sanpera, Bru{\ss}, and Lewenstein introduced Schmidt number witnesses and studied their connection with bound entanglement~\cite{SBL}. A bipartite entangled state is said to be bound entangled if no maximally entangled pair can be distilled from it by local operations and classical communication, even asymptotically~\cite{distill}. Entangled states having a positive partial transpose (PPT) are bound entangled~\cite{Peres,PH,distill}. Throughout this paper, we restrict our attention to PPT entangled states.

The smallest bipartite systems admitting PPT entanglement are $2\otimes4$ and $3\otimes3$~\cite{HHH,PH}. In the former case, the Schmidt number of every entangled state is necessarily two. In the case of two qutrits, an entangled state can have Schmidt number either two or three. Sanpera \textit{et al.} conjectured that all two-qutrit PPT entangled states have Schmidt number two~\cite{SBL}. In 2016, Yang, Leung, and Tang~\cite{YLT} settled this conjecture by showing that every $2$-positive linear map from $M_3(\C)$ to $M_3(\C)$ is decomposable. An independent proof by Choi was also reported in Ref.~\cite{YLT}.

A natural question is whether the Schmidt number of PPT entangled states can be arbitrarily large. The volume estimates of Szarek, Werner, and {\.Z}yczkowski~\cite{SWZ} imply the existence of PPT states whose Schmidt number grows linearly with the local dimension~\cite{Huber}. Chen, Yang, and Tang~\cite{CYT} showed that there exist PPT entangled states of any prescribed Schmidt number. Their construction gives a logarithmic growth with the local dimension. Huber \textit{et al.}~\cite{Huber} gave an explicit family of PPT states in $\C^d\otimes\C^d$ with Schmidt number at least $\lceil(d-1)/4\rceil$ and also studied the Schmidt number of random PPT states.

Using the properties of the antisymmetric subspace studied by Sindici and Piani~\cite{SP}, P\'al and V\'ertesi~\cite{PV} constructed PPT states of Schmidt number $d/2$ for even $d\geq4$. In particular, their construction gives a PPT state of Schmidt number three in $6\otimes6$. Cariello~\cite{Cariello} related the Schmidt number of states supported on the antisymmetric subspace to that of a class of PPT states. More recently, Park~\cite{Park} studied this problem using symplectic group symmetry and obtained explicit indecomposable $k$-positive maps on $M_d(\C)$ for $1\leq k\leq d/2-1$ in even dimensions.

One can also ask what the smallest local dimensions are in which a PPT state of Schmidt number three exists~\cite{PV}. Considerable progress in this direction was made by Krebs and Gachechiladze~\cite{KG1,KG2}. Using generalized grid states and a range criterion for the Schmidt number, they constructed PPT states of Schmidt number three in $5\otimes5$ and $4\otimes12$~\cite{KG1}. Subsequently, they introduced the notion of local extensions of quantum states~\cite{KG2}. Starting with a two-qutrit PPT entangled state they obtained, by local extension, a PPT state of Schmidt number three in $4\otimes5$. Interestingly, the intermediate $4\otimes4$ state in their construction has Schmidt number two. They also obtained examples of Schmidt numbers four and five in $7\otimes7$ and $9\otimes9$, respectively.

We denote the maximum Schmidt number of a PPT state in $\C^m\otimes\C^n$ by $\mppt(m,n)$. In a recent work, Johnston and Lovitz~\cite{JL} showed that
\begin{equation}
 \mppt(d,d)\geq d-\lfloor\sqrt{2d-1}\rfloor .
 \label{eq:jl}
\end{equation} 
Thus, the ratio $\mppt(d,d)/d$ tends to unity as $d$ tends to infinity. For $d=4$, however, Eq.~\eqref{eq:jl} gives a lower bound of only two.

On the other hand, it has been conjectured that $\mppt(d,d)\leq d-1$ for $d\geq2$~\cite{CMW}. Very recently, Lee~\cite{Lee} proved this conjecture for $d=4$. He showed that for any two-ququart PPT state one can find a rank-two local projection on either subsystem such that the projected state is separable. Using the local projection bound~\cite{CYT,KG2}, it follows that
\begin{equation}
 2\leq\mppt(4,4)\leq3 .
\end{equation}
Lee left open the question of whether the upper bound is attained~\cite{Lee}.

In the present work we show that $\mppt(4,4)=3$. Correspondingly, we obtain an indecomposable $2$-positive map on $M_4(\C)$. We start with a PPT entangled state in $2\otimes4$ and extend only the first subsystem. The extension is obtained by introducing an antisymmetric component which leaves the original $2\otimes4$ block unchanged. We use the same quadratic form to detect entanglement in the smaller state and to construct a Schmidt number witness for its extension.

The paper is organized as follows. In Sec.~\ref{sec:pre} we recall some results on Schmidt number witnesses and positive maps. In Sec.~\ref{sec:core} we construct the $2\otimes4$ state and in Sec.~\ref{sec:ext} we obtain its local extension. In Sec.~\ref{sec:map} we construct the indecomposable $2$-positive map and study its Choi decomposition. We conclude in Sec.~\ref{sec:end}.

\section{Preliminaries}\label{sec:pre}

Let $\rho$ be a bipartite state acting on $\C^m\otimes\C^n$. Its Schmidt number is defined as~\cite{TH}
\begin{equation}
 \SN(\rho)=\min_{\{p_i,\psi_i\}}\max_{i}\SR(\psi_i),
 \label{eq:sn}
\end{equation}
where the minimum is over all pure state decompositions $\rho=\sum_i p_i\pr{\psi_i}$ with $p_i>0$, and $\SR(\psi_i)$ is the Schmidt rank of $\ket{\psi_i}$. It is convenient to absorb $\sqrt{p_i}$ in $\ket{\psi_i}$ and work with unnormalized vectors. We identify an $m\times n$ matrix $X$ with the vector $\ket X=\sum_{i,j}X_{ij}\ket{ij}$, so that $\SR(\ket X)=\rank X$. We use $P_X=\pr X$ and denote partial transposition on the first subsystem by $\Gamma$.

Let $\cS_k$ denote the set of states of Schmidt number at most $k$. A Schmidt number witness for $\rho\in\cS_{k+1}\setminus\cS_k$ is a Hermitian operator $W$ satisfying~\cite{SBL,CS}
\begin{align}
 \tr(W\sigma)&\geq0\quad\text{for all }\sigma\in\cS_k,\nonumber\\
 \tr(W\rho)&<0 .
 \label{eq:wit}
\end{align}
The first condition, known as $k$-block positivity, is equivalent to $\bra X W\ket X\geq0$ for all $X$ of rank at most $k$.

A linear map $\Phi:M_m(\C)\rightarrow M_n(\C)$ is $k$-positive if $\id_k\otimes\Phi$ is positive. Under the Choi--Jamio{\l}kowski isomorphism~\cite{Jam,Choi}, the Choi matrix
\begin{equation}
 C_\Phi=\sum_{i,j=0}^{m-1} E_{ij}\otimes\Phi(E_{ij}),\qquad E_{ij}=\ket i\bra j ,
\end{equation}
is $k$-block positive if and only if $\Phi$ is $k$-positive. A map is decomposable if it can be written as $\Phi_1+\Phi_2\circ T$, with $\Phi_1,\Phi_2$ completely positive and $T$ the transposition map. Equivalently, $C_\Phi=A+B^\Gamma$ for some $A,B\geq0$. For a PPT state $\rho$, we then have
\begin{equation}
 \tr(C_\Phi\rho)=\tr(A\rho)+\tr(B\rho^\Gamma)\geq0 .
\end{equation}
Hence a witness detecting a PPT state is necessarily indecomposable~\cite{CS}. Conversely, the dual of the cone of PPT operators is the cone of operators of the form $A+B^\Gamma$ with $A,B\geq0$. It follows that $\mppt(m,n)>k$ if and only if there exists an indecomposable $k$-positive map from $M_m(\C)$ to $M_n(\C)$~\cite{Huber}.

For a rank-$r$ projection $Q$ on $\C^m$, write $\rho_Q=(Q\otimes I)\rho(Q\otimes I)$. Whenever $\rho_Q\neq0$,
\begin{equation}
 \SN(\rho_Q)\leq\SN(\rho)\leq\SN(\rho_Q)+m-r .
 \label{eq:peel}
\end{equation}
Here and in what follows the Schmidt number of a nonzero positive operator is that of its normalized state. The first inequality follows from the monotonicity of Schmidt number under local projections. The second is the projection bound of Refs.~\cite{CYT,KG2}. In the terminology of Ref.~\cite{KG2}, $\rho$ is an $(m-r,0)$-local extension of $\rho_Q$. We use both inequalities in Eq.~\eqref{eq:peel} below.

\section{A PPT entangled state in \texorpdfstring{$2\otimes4$}{2 x 4}}\label{sec:core}

We first construct a $2\otimes4$ PPT entangled state for which the product vectors in its range admit a simple parametrization. This allows us to obtain a quadratic form that will also be used to determine the Schmidt number of its local extension.

Consider the following five unnormalized vectors in $\C^2\otimes\C^4$,
\begin{align}
 \ket{D_0}&=\ket{00},\qquad \ket{D_4}=\ket{13},\nonumber\\
 \ket{D_j}&=\ket{0j}+\ket{1,j-1},\quad j=1,2,3 .
 \label{eq:d}
\end{align}
We associate with them the operator
\begin{align}
 \tau&=\sum_{j=0}^4h_j P_{D_j},\nonumber\\
 (h_0,h_1,h_2,h_3,h_4)&=(1+s,1,1,9,81+s).
 \label{eq:core}
\end{align}
The partial transpose of $\tau$ is a direct sum of the two scalars $h_1,h_3$ and the three matrices
\begin{equation}
 \begin{pmatrix}h_j&h_{j+1}\\h_{j+1}&h_{j+2}\end{pmatrix},
 \quad j=0,1,2 ,
 \label{eq:blocks}
\end{equation}
acting on $\operatorname{span}\{\ket{0j},\ket{1,j+1}\}$, respectively. Their determinants are $s,8,s$. Thus $\tau$ is PPT for all $s\geq0$.

Any vector in the range of $\tau$ is of the form $\ket{D(y)}=\sum_{j=0}^4y_j\ket{D_j}$, with coefficient matrix
\begin{equation}
 D(y)=\begin{pmatrix}
 y_0&y_1&y_2&y_3\\y_1&y_2&y_3&y_4
 \end{pmatrix}.
 \label{eq:D}
\end{equation}
If $\ket{D(y)}$ is a product vector and the first row is nonzero, the two rows are proportional. Consequently,
\begin{equation}
 y=y_0(1,z,z^2,z^3,z^4)^\T,\quad z\in\C .
 \label{eq:z}
\end{equation}
The only remaining product vector, up to normalization, is $\ket{D_4}$. Notice that the product vectors given by Eq.~\eqref{eq:z} already span the range. It suffices to choose any five distinct values of $z$. We therefore have to determine whether projectors onto these vectors can reproduce the matrix elements of $\tau$.

\begin{lemma}\label{lem:seed}
The operator $\tau$ in Eq.~\eqref{eq:core} is PPT entangled for $0\leq s<4/9$.
\end{lemma}
\begin{dem}
Each vector in an ensemble for $\tau$ belongs to its range, since its overlap with every vector in the kernel must vanish. If $\tau=\sum_\ell P_{D(y^{(\ell)})}$, the linear independence of the five vectors in Eq.~\eqref{eq:d} implies
\begin{equation}
 \sum_\ell y_i^{(\ell)}\overline{y_j^{(\ell)}}=h_i\delta_{ij}.
 \label{eq:moment}
\end{equation}
Thus the sum of $q(y)=y^\dagger H y$ over the unnormalized vectors is independent of the decomposition. We choose $H$ so that this sum is negative, whereas $q(y)$ is nonnegative on every product vector in the range.

We motivate the choice of $H$ as follows. For a real polynomial $p(t)=\sum_{j=0}^4p_jt^j$, the diagonal form $\sum_j p_j|y_j|^2$ on the vectors in Eq.~\eqref{eq:z} is $|y_0|^2p(|z|^2)$. Its value on $\ket{D_4}$ is $p_4$. Define the linear functional $\mathcal L(p)=\sum_j h_j p_j$. By Eq.~\eqref{eq:moment}, $\mathcal L(p)$ is the sum of the diagonal form over the ensemble. Now let $u=t-1$ and $v=t(t-9)$. Our choice of $h_j$ gives
\begin{equation}
 \mathcal L(u^2)=\mathcal L(v^2)=s,\qquad
 \mathcal L(uv)=8 .
\end{equation}
Thus $u^2+v^2-uv/9$ is nonnegative for real $t$, whereas its image under $\mathcal L$ is $2s-8/9$.

There is some freedom in choosing the off-diagonal entries of $H$ since they do not contribute to the sum in Eq.~\eqref{eq:moment}. We exploit this freedom so that the negative term in $q$ depends on only one linear combination of the amplitudes. Explicitly, define $f(y)=y_1+3y_3$ and
\begin{align}
 q(y)={}&\left|y_0+\tfrac{81}{10}y_2\right|^2+
          \left|y_4+\tfrac9{10}y_2\right|^2 \nonumber\\
 &+\tfrac{7511}{450}|y_2|^2+\tfrac{80}{9}|y_3|^2-3|f(y)|^2 .
 \label{eq:q}
\end{align}
For $y=(1,z,z^2,z^3,z^4)^\T$ and $t=|z|^2>0$, we obtain
\begin{equation}
 q(y)=u^2+v^2+2uv
 \left(\frac9{10}\frac{\operatorname{Re} z^2}{t}-\frac1{18}\right).
 \label{eq:poly}
\end{equation}
The modulus of the term in parentheses is bounded by $43/45$. Hence $q(y)\geq0$. This also holds for $z=0$ and for $\ket{D_4}$. On the other hand, using Eq.~\eqref{eq:moment},
\begin{align}
 \sum_\ell q(y^{(\ell)})&=h_0-3h_1+\tfrac{748}{9}h_2
                  -\tfrac{163}{9}h_3+h_4\nonumber\\
 &=2s-\tfrac89 .
 \label{eq:mean}
\end{align}
For $s<4/9$ this rules out a product state decomposition of $\tau$.
\end{dem}

We emphasize two properties of the above construction. The first follows from the proof of Lemma~\ref{lem:seed} and the second follows directly from Eq.~\eqref{eq:q},
\begin{align}
 \rank D(y)\leq1&\ \Longrightarrow\ q(y)\geq0,\nonumber\\
 f(y)=0&\ \Longrightarrow\ q(y)\geq0 .
 \label{eq:two}
\end{align}
While the first property suffices to detect the entanglement of $\tau$, the second one will be useful in constructing its local extension. Hereafter, we fix $s=1/9$, so that the value in Eq.~\eqref{eq:mean} is $-2/3$.

\section{A two-ququart PPT state of Schmidt number three}\label{sec:ext}

Every pure state decomposition of a local extension of $\tau$ induces a decomposition of $\tau$ under the corresponding projection. We choose the extension so that every vector of Schmidt rank at most two in its range projects onto a vector satisfying one of the conditions in Eq.~\eqref{eq:two}.

To construct such a $(2,0)$-local extension, we identify the local basis vectors $\ket0,\ket1$ of the first subsystem of $\tau$ with $\ket2,\ket3$, respectively, in $\C^4$. Keeping $D(y)$ as the last two rows, we choose the coefficient matrix to be
\begin{equation}
 X_\delta(y,a,b,c)=
 \begin{pmatrix}
 a& b+\delta f(y)&y_0&y_1\\
 b-\delta f(y)&c&y_1&y_2\\
 y_0&y_1&y_2&y_3\\
 y_1&y_2&y_3&y_4
 \end{pmatrix},
 \label{eq:X}
\end{equation}
where $a,b,c\in\C$ and $\delta$ is real. All the entries of $X_\delta$ are symmetric under interchange of the two subsystems except for the coefficients of $\ket{01}$ and $\ket{10}$. Their difference is $2\delta f(y)$.

Let $e_j$ be the $j$th standard basis vector of $\C^5$, $X_j=X_\delta(e_j,0,0,0)$ and $U=E_{01}+E_{10}$. The five vectors $\ket{X_j}$ are shown in Fig.~\ref{fig:grid}. Define
\begin{align}
 R_\delta &=\sum_{j=0}^4 h_j P_{X_j}+\lambda N,\qquad
 \rho_\delta=\frac{R_\delta}{\tr R_\delta},\label{eq:rho}\\
 N&=2P_{E_{00}}+2P_{E_{11}}+P_U .\label{eq:N}
\end{align}
The operator $N$ is twice the projector onto the symmetric subspace of $\mathcal H_0\otimes\mathcal H_0$, where $\mathcal H_0=\operatorname{span}\{\ket0,\ket1\}$. It is separable, as $N/6$ is the uniform mixture of $\ket{\varphi}\otimes\ket{\varphi}$ over the six eigenstates $\ket{\varphi}$ of the Pauli matrices. Its inclusion allows us to make the partial transpose of $R_\delta$ positive definite without affecting the projection onto the original $2\otimes4$ subspace.

\begin{theorem}\label{thm:main}
For $\lambda\geq500$ and $0<\delta\leq1/1080$, the state $\rho_\delta$ in Eq.~\eqref{eq:rho} is a two-ququart PPT state of Schmidt number three. It has rank eight and its partial transpose is positive definite.
\end{theorem}

\begin{dem}
The five matrices $X_j$ are linearly independent on their last two rows, whereas $E_{00},E_{11}$, and $U$ vanish on these rows. Hence $R_\delta$ has rank eight and its range $\mathcal R_\delta$ consists precisely of the vectors in Eq.~\eqref{eq:X}. We prove positivity of the partial transpose in Appendix~\ref{app:ppt}.

\begin{figure}[!htbp]
\centering
\begin{tikzpicture}[x=0.343cm,y=-0.343cm]
\foreach \n in {0,...,4}{
  \begin{scope}[shift={({5.05*\n},0)}]
    \fill[black!8] (-.44,1.5) rectangle (3.44,3.44);
    \foreach \r in {0,...,3}{
      \foreach \c in {0,...,3}{
       \draw[black!45,line width=.3pt] (\c,\r) circle (1.05pt);
      }
    }
    \draw[densely dashed,line width=.35pt] (-.44,1.5)--(3.44,1.5);
    \ifcase\n\relax
       \foreach \c/\r in {2/0,0/2} \fill (\c,\r) circle (2.1pt);
    \or
       \foreach \c/\r in {3/0,2/1,1/2,0/3} \fill (\c,\r) circle (2.1pt);
    \or
       \foreach \c/\r in {3/1,2/2,1/3} \fill (\c,\r) circle (2.1pt);
    \or
       \foreach \c/\r in {3/2,2/3} \fill (\c,\r) circle (2.1pt);
    \or
       \fill (3,3) circle (2.1pt);
    \fi
    \ifodd\n\relax
     \node[fill=white,inner sep=0pt] at (1,0) {\scriptsize$+$};
     \node[fill=white,inner sep=0pt] at (0,1) {\scriptsize$-$};
    \fi
    \node at (1.5,4.25) {\small$\ket{X_{\n}}$};
  \end{scope}
}
\end{tikzpicture}
\caption{\label{fig:grid}Coefficient matrices of the five pure states in Eq.~\eqref{eq:rho}. Rows and columns correspond to the first and second subsystems, respectively, with indices starting at zero. A filled circle denotes amplitude one and an open circle denotes zero. The signs indicate amplitudes $\pm\delta$ in $\ket{X_1}$ and $\pm3\delta$ in $\ket{X_3}$. The shaded rows give the vectors $\ket{D_j}$ of Eq.~\eqref{eq:d}.}
\end{figure}
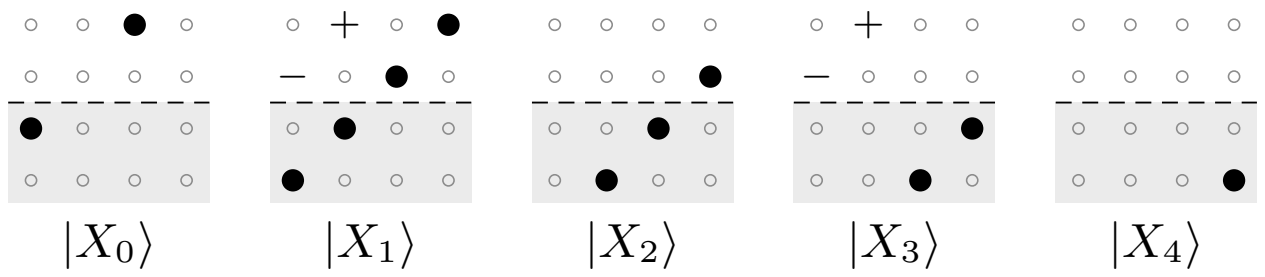

Suppose that $\ket{X}\in\mathcal R_\delta$ has Schmidt rank at most two. If the last two rows of $X$ are linearly dependent, $\rank D(y)\leq1$ and hence $q(y)\geq0$ by Eq.~\eqref{eq:two}. Otherwise, the last two rows span the row space of $X$. Writing Eq.~\eqref{eq:X} in block form,
\begin{equation}
 X=\begin{pmatrix} A&B^\T\\B&C\end{pmatrix},
 \quad D(y)=[\,B\ \ C\,],\quad C=C^\T ,
\end{equation}
there exists a $2\times2$ matrix $L$ such that
\begin{equation}
 A=LB,\qquad B^\T=LC .
\end{equation}
It follows that $A=LCL^\T$ is symmetric. Comparing the two off-diagonal entries of $A$ in Eq.~\eqref{eq:X}, we obtain
\begin{equation}
 2\delta f(y)=0 .
 \label{eq:skew}
\end{equation}
Since $\delta\neq0$, we have $f(y)=0$ and hence $q(y)\geq0$ by Eq.~\eqref{eq:two}.

If $R_\delta$ admitted a decomposition into projectors onto vectors of Schmidt rank at most two, every vector in this decomposition would belong to $\mathcal R_\delta$. Projecting the decomposition onto the last two rows would give a decomposition of $\tau$ with
\begin{equation}
 0\leq\sum_\ell q(y^{(\ell)})=-\tfrac23 ,
 \label{eq:contra}
\end{equation}
which is a contradiction. Hence $\SN(\rho_\delta)\geq3$. The upper bound $\SN(\rho_\delta)\leq3$ follows from the result of Lee~\cite{Lee}.
\end{dem}

\begin{corollary}\label{cor:lee}
The maximum Schmidt number of a two-ququart PPT state is three.
\end{corollary}
This follows from Theorem~\ref{thm:main} and the upper bound of Lee~\cite{Lee}. In particular, $d=4$ is the smallest $d$ for which a PPT state in $\C^d\otimes\C^d$ can have Schmidt number three~\cite{HHH,YLT}.

\section{An indecomposable \texorpdfstring{$2$-positive map on $M_4(\C)$}{2-positive map on M4}}\label{sec:map}

We now construct a $2$-positive map which detects $\rho_\delta$ for a fixed $0<\delta\leq1/1080$. We recall that every $2$-positive map on $M_3(\C)$ is decomposable~\cite{YLT} and that every $3$-positive map on $M_4(\C)$ is decomposable~\cite{Lee}. We consider the remaining case of $2$-positive maps on $M_4(\C)$.

\begin{theorem}\label{thm:map}
There exists an indecomposable $2$-positive map $\Phi:M_4(\C)\rightarrow M_4(\C)$ whose Choi matrix has one negative and fifteen positive eigenvalues.
\end{theorem}
\begin{dem}
Let $P$ be the orthogonal projection onto $\mathcal R_\delta$, $\Pi=I-P$ and define the linear map $E$ by
\begin{equation}
 E\ket X=(X_{20},X_{21},X_{22},X_{23},X_{33})^\T .
\end{equation}
Thus $E\ket{X_\delta(y,a,b,c)}=y$. With $H$ defined by $q(y)=y^\dagger H y$ in Eq.~\eqref{eq:q}, consider
\begin{align}
 W&=PE^\dagger HEP+\epsilon I+\mu\Pi,\label{eq:W}\\
 \epsilon&=\frac1{3\tr R_\delta},\qquad\mu>0.\nonumber
\end{align}
For a unit vector $\ket X$ of Schmidt rank at most two in $\mathcal R_\delta$, we have $\bra XW\ket X\geq\epsilon$. We claim that $W$ is strictly positive on all such unit vectors in the full Hilbert space for sufficiently large $\mu$.

Suppose this were not the case. Let $\mu_j\to\infty$ and choose unit vectors $\ket{V_j}$ of Schmidt rank at most two with nonpositive expectation values. Since the first term in Eq.~\eqref{eq:W} is bounded, $\|\Pi\ket{V_j}\|\to0$. A convergent subsequence gives a unit vector in $\mathcal R_\delta$ of Schmidt rank at most two on which the first term has expectation at most $-\epsilon$. This contradicts the proof of Theorem~\ref{thm:main}. We give an explicit value of $\mu$ in Appendix~\ref{app:wit}.

Since $\Pi R_\delta=0$, Eq.~\eqref{eq:mean} gives
\begin{equation}
 \tr(WR_\delta)=-\tfrac23+\epsilon\tr R_\delta=-\tfrac13 .
 \label{eq:det}
\end{equation}
The quadratic form of $W$ is strictly positive on nonzero vectors in the hyperplane $f(EP\ket X)=0$ by Eq.~\eqref{eq:q}. Hence it has at most one nonpositive eigenvalue. Equation~\eqref{eq:det} implies that this eigenvalue is negative. Finally, let
\begin{equation}
 \Phi(Z)=\tr_A[(Z^\T\otimes I)W] .
 \label{eq:map}
\end{equation}
Then $C_\Phi=W$ is $2$-block positive and detects a PPT state. Consequently, $\Phi$ is $2$-positive and indecomposable.
\end{dem}

For comparison, consider $W_\psi=\alpha I-\pr{\psi}$ for a unit vector $\ket{\psi}$. If $s_1$ is its largest Schmidt coefficient, positivity of $W_\psi$ on product vectors requires $\alpha\geq s_1^2$. Since the largest eigenvalue of $(\pr{\psi})^\Gamma$ is $s_1^2$, we have $W_\psi^\Gamma\geq0$. Such a witness cannot detect any PPT entangled state. This is a special case of the spectral conditions studied by Chru{\'s}ci{\'n}ski \textit{et al.}~\cite{CKS}. In Eq.~\eqref{eq:W}, the term $\mu\Pi$ increases the expectation value outside $\mathcal R_\delta$ without contributing to $\tr(WR_\delta)$. This allows us to impose $2$-block positivity while retaining the negative expectation value on the PPT state.

The decomposition theorem used by Yang \textit{et al.}~\cite{YLT,Yang} relates a $2$-positive map on $M_m(\C)$ to a positive map on $M_{m-1}(\C)$ by subtracting a completely positive map. For $m=3$ the remaining map from $M_2(\C)$ to $M_3(\C)$ is necessarily decomposable~\cite{Wor}. We show explicitly what happens for the map in Eq.~\eqref{eq:map} for an arbitrary choice of the direction to be removed.

Let $\ket u\in\C^4$ be any unit vector and $Q=(I-\pr u)\otimes I$. In a local basis of the first subsystem with $\ket u$ as the first basis vector, we write
\begin{equation}
 W=\begin{pmatrix}A_u&B_u\\B_u^\dagger&C_u\end{pmatrix},
 \quad A_u=(\bra u\otimes I)W(\ket u\otimes I).
\end{equation}
The $4\times4$ matrix $A_u$ is positive definite since $\bra b A_u\ket b=\bra{u,b}W\ket{u,b}>0$ for all nonzero $\ket b\in\C^4$. The Choi decomposition is then given by
\begin{align}
 W&=L_u+\begin{pmatrix}0&0\\0&Z_u\end{pmatrix},\nonumber\\
 L_u&=\begin{pmatrix}A_u&B_u\\B_u^\dagger&B_u^\dagger A_u^{-1}B_u\end{pmatrix},\nonumber\\
 Z_u&=C_u-B_u^\dagger A_u^{-1}B_u .
 \label{eq:schur}
\end{align}
Here $L_u\geq0$ since $L_u=F^\dagger A_u^{-1}F$ with $F=[\,A_u\ \ B_u\,]$, and $Z_u$ is the Schur complement of $A_u$ in $W$. For any product vector $\ket x$ in $\C^3\otimes\C^4$, identified with $u^\perp\otimes\C^4$, we have
\begin{equation}
 \bra x Z_u\ket x=\min_{\ket b\in\C^4}
 \bra{\psi_b}W\ket{\psi_b}\geq0 ,
\end{equation}
where $\ket{\psi_b}=\ket u\otimes\ket b+\ket x$ has Schmidt rank at most two. Thus $Z_u$ is block positive. Denoting the $12\times12$ principal block of $R_\delta$ corresponding to $C_u$ by $R_u$, we obtain
\begin{align}
 \tr(Z_u R_u)
 &=\tr(WR_\delta)-\tr(L_uR_\delta)\nonumber\\
 &=-\tfrac13-\tr(L_uR_\delta)<0 .
 \label{eq:reduced}
\end{align}
Since $R_u$ represents $QR_\delta Q$ on $u^\perp\otimes\C^4$, it is PPT. Thus $Z_u$ is indecomposable and detects $R_u$. Moreover, $W$ is congruent to $A_u\oplus Z_u$ by block Gaussian elimination. It follows that $Z_u$ also has exactly one negative eigenvalue. The same proof holds for a projection on the second subsystem.

It follows from Eq.~\eqref{eq:reduced} that every rank-three local projection on either subsystem gives a nonzero PPT entangled state. Entanglement of the projected states is also a consequence of Eq.~\eqref{eq:peel}, as noted in Ref.~\cite{Lee}. The Choi decomposition additionally provides an entanglement witness for each of them.

\section{Conclusions}\label{sec:end}

We have constructed a two-ququart PPT state of Schmidt number three and an indecomposable $2$-positive linear map on $M_4(\C)$. Together with the result of Lee~\cite{Lee}, this determines the maximum Schmidt number of two-ququart PPT states. In terms of positive maps, the smallest $k$ for which every $k$-positive map on $M_4(\C)$ is decomposable is three.

The construction relies on a single antisymmetric component in Eq.~\eqref{eq:X}. Its presence restricts the decompositions of the projected state which can arise from Schmidt rank two vectors in the extended space.

Every rank-three local projection on either subsystem preserves PPT entanglement. The corresponding Choi decomposition gives an indecomposable positive map for each projection. Whether there exists an indecomposable $2$-positive map from $M_3(\C)$ to $M_4(\C)$ remains an open question~\cite{YLT}.

\section*{AI Statement}

The author used \mbox{OpenAI}'s ChatGPT (GPT-6-6.2) to assist with the mathematical development and literature review, and \mbox{OpenAI} Codex (GPT-6.3 Astra) to help develop and check the proof of Theorem~\ref{thm:main}. Both tools were used in drafting and editing the manuscript. The author independently verified the arguments, including each step of the proof of Theorem~\ref{thm:main}, and takes full responsibility for the correctness of this work.

\section*{Acknowledgments}

\begingroup
\rightskip=0pt plus 1.5em
The author acknowledges financial support from the project \textquotedblleft Technology Vertical -- Quantum Communication\textquotedblright{} under the National Quantum Mission of the Department of Science and Technology (DST), Government of India (Sanction Order No. \mbox{DST/QTC/NQM/QComm/2024/2(G)}).\par
\endgroup

\onecolumngrid
\vspace*{12pt}
\appendix
\section{Positivity of the partial transpose}\label{app:ppt}

We give the details of the PPT condition for Eq.~\eqref{eq:rho}. It suffices to take $\lambda=500$ since, on the two-qubit subspace $\cA=\operatorname{span}\{\ket{00},\ket{01},\ket{10},\ket{11}\}$,
\begin{equation}
 N^\Gamma=I_{\cA}+\pr{\Omega},\qquad
 \ket{\Omega}=\ket{00}+\ket{11},
\end{equation}
and $N^\Gamma$ vanishes on $\cA^\perp$.

We first put $\delta=0$. Using $(P_X^\Gamma)_{ij,kl}=X_{kj}\overline{X_{il}}$, we obtain the following direct sum decomposition of $R_0^\Gamma$. In the first column we specify the basis of each block, abbreviating $\ket{ij}$ to $ij$. Each list in the same row gives one copy of the indicated matrix.
\begin{equation}
\renewcommand{\arraystretch}{1.04}
\begin{array}{c@{\ \ }c}
 (00,11,22,33)&
 \begin{pmatrix}
 1000&500&10/9&1\\
 500&1000&1&1\\
 10/9&1&1&9\\
 1&1&9&730/9
 \end{pmatrix}\\[9pt]
 \begin{matrix}(01,23,12)\\(10,32,21)\end{matrix}&
 \begin{pmatrix}500&1&0\\1&9&1\\0&1&1\end{pmatrix}\\[9pt]
 (02,13), (20,31)&
 \begin{pmatrix}10/9&1\\1&1\end{pmatrix}\\[8pt]
 (03), (30)&(1)
\end{array}
\label{eq:ptblocks}
\end{equation}
For example, $\ket{X_3}=\ket{23}+\ket{32}$ at $\delta=0$. Its contribution after partial transposition gives two diagonal entries of weight nine on $23,32$ and two off-diagonal entries connecting $22$ and $33$.

The principal block $G$ on $(22,33)$ has determinant $1/9$ and is positive definite. Taking its Schur complement changes only the block on $(00,11)$. With $B=\left(\begin{smallmatrix}10/9&1\\1&1\end{smallmatrix}\right)$, the new block is
\begin{align}
 &\begin{pmatrix}1000&500\\500&1000\end{pmatrix}
 -B\begin{pmatrix}730&-81\\-81&9\end{pmatrix}B^\T\nonumber\\
 &\qquad=\begin{pmatrix}21851/81&-1342/9\\-1342/9&423\end{pmatrix}.
\end{align}
This matrix is greater than $100 I_2$ by diagonal dominance. Each $3\times3$ block in Eq.~\eqref{eq:ptblocks} is greater than $I_3/2$, as can be seen by subtracting $I_3/2$ and taking the Schur complement of the two end entries. Each of the two copies of $B$ has determinant $1/9$ and trace $19/9$. Thus its smallest eigenvalue is at least $1/19$. The full Schur complement of $G$ in $R_0^\Gamma$ is bounded below by $I_{14}/19$.

For nonzero $\delta$, only the vectors $\ket{X_1}$ and $\ket{X_3}$ change. Denote their coefficient matrices at $\delta=0$ by $Y_1$ and $Y_3$, respectively, and set $J=E_{01}-E_{10}$. Since $X_1=Y_1+\delta J$ and $X_3=Y_3+3\delta J$, we have
\begin{align}
 \Delta&=R_\delta^\Gamma-R_0^\Gamma\nonumber\\
 &=\delta C(Y_1)+27\delta C(Y_3)+82\delta^2P_J^\Gamma,\nonumber\\
 C(Y)&=(\ket J\bra Y+\ket Y\bra J)^\Gamma .
\end{align}
The rows and columns of $\Delta$ indexed by $22,33$ vanish. Hence the change in the Schur complement is precisely the restriction of $\Delta$ to the remaining fourteen dimensions.

The matrix elements of $(\ket J\bra Y)^\Gamma$ are $J_{kj}\overline{Y_{il}}$ in row $ij$ and column $kl$. For $Y=Y_1,Y_3$ this matrix has at most one nonzero entry per row and column, of modulus one. Hence $\|C(Y_1)\|_{\op}\leq2$. In the case of $Y_3$, the matrix maps the span of $02,03,12,13$ to the orthogonal span of $20,21,30,31$ and annihilates the remaining basis vectors. Thus $\|C(Y_3)\|_{\op}=1$. Also $\|P_J^\Gamma\|_{\op}=1$. For $0\leq\delta\leq1/1080$,
\begin{equation}
 \|\Delta\|_{\op}\leq29\delta+82\delta^2<1/19 .
\end{equation}
It follows that the Schur complement remains positive definite and hence $R_\delta^\Gamma>0$.

\section{Explicit Schmidt number witness}\label{app:wit}

For completeness, we specify the coefficient $\mu$ in Eq.~\eqref{eq:W}. The matrix associated with Eq.~\eqref{eq:q} is
\begin{equation}
 H=\begin{pmatrix}
 1&0&81/10&0&0\\
 0&-3&0&-9&0\\
 81/10&0&748/9&0&9/10\\
 0&-9&0&-163/9&0\\
 0&0&9/10&0&1
 \end{pmatrix}.
\end{equation}
Let $S$ have columns $\ket{X_0},\ldots,\ket{X_4},\ket{E_{00}},\ket{E_{11}}$, and $\ket U$. Then $P=S(S^\dagger S)^{-1}S^\dagger$. Put
\begin{align}
 M&=1+\sum_{i,j=0}^4|H_{ij}|,\qquad \eta=\frac{\epsilon}{100M},\nonumber\\
 d_0&=\frac{\delta\eta^3}{10},\qquad \mu=\frac{M}{d_0^2}.
 \label{eq:constants}
\end{align}
In particular, for $\delta=1/1080$ and $\lambda=500$ all entries of $W$ are rational.

Let $\rank X\leq2$ and $\|X\|_{\hs}=1$. Write $\ket{X'}=P\ket X$, $y=E\ket{X'}$ and $d=\|X-X'\|_{\hs}$. Here $\|\cdot\|_{\hs}$ is the Hilbert--Schmidt norm. We have $\|y\|\leq1$ and
\begin{equation}
 \bra XW\ket X=q(y)+\epsilon+M d^2/d_0^2 .
\end{equation}
If $d\geq d_0$, this is positive since $\|H\|_{\op}<M$. Suppose $d<d_0$. Denote the last two rows of $X$ by $D_X$. Then $\|D_X-D(y)\|_{\hs}\leq d$. We distinguish two cases.

\textit{Case 1.} The smaller singular value of $D_X$ is less than $\eta$. The corresponding left singular vector gives $\alpha,\beta\in\C$ with $|\alpha|^2+|\beta|^2=1$ such that
\begin{align}
 \|F_{\alpha,\beta} y\|&\leq\eta+d,\nonumber\\
 F_{\alpha,\beta}y&=(\alpha y_j+\beta y_{j+1})_{j=0}^3 .
\end{align}
The distance of $y$ from $\ker F_{\alpha,\beta}$ is at most $6\|F_{\alpha,\beta}y\|$. Indeed, solve $F_{\alpha,\beta}v=w$ for $w=F_{\alpha,\beta}y$. When $|\beta|\geq|\alpha|$, take $v_0=0$ and solve successively for the other entries. Each is bounded in modulus by $\sqrt2\sum_j|w_j|\leq2\sqrt2\|w\|$. Thus $\|v\|\leq4\sqrt2\|w\|$. Otherwise start from $v_4=0$ and proceed backwards.

Let $y'$ be the orthogonal projection of $y$ onto $\ker F_{\alpha,\beta}$. Then $\|y'\|\leq1$, $\|y-y'\|\leq12\eta$, and $\rank D(y')\leq1$. From Eq.~\eqref{eq:two},
\begin{align}
 q(y)&\geq q(y')-2M\|y-y'\|\nonumber\\
 &\geq-24M\eta>-\epsilon .
\end{align}

\textit{Case 2.} The smaller singular value is at least $\eta$. The first two rows of $X$ are $LD_X$ with $\|L\|_{\op}\leq1/\eta$, as follows by using the Moore--Penrose inverse of $D_X$. Put $K=[\,I_2\ \ {-L}\,]$. Since $KX=0$,
\begin{align}
 \|KX'K^\T\|_{\op}&=\|K(X'-X)K^\T\|_{\op}\nonumber\\
 &\leq(1+\eta^{-2})d .
\end{align}
From Eq.~\eqref{eq:X}, the antisymmetric part of $KX'K^\T$ is $\delta f(y)\left(\begin{smallmatrix}0&1\\-1&0\end{smallmatrix}\right)$. Taking the antisymmetric part cannot increase the operator norm. Hence
\begin{equation}
 \delta |f(y)|\leq(1+\eta^{-2})d<\delta\eta .
\end{equation}
Equation~\eqref{eq:q} now gives $q(y)\geq-3\eta^2>-\epsilon$. In both cases $\bra X W\ket X>0$, as required.

\end{document}